\documentclass[%
 reprint,
superscriptaddress,
showpacs,
 amsmath,amssymb,
 aps,
pre,
]{revtex4-1}

\usepackage{graphicx}
\usepackage{dcolumn}
\usepackage{bm}

\usepackage{epstopdf}
\usepackage{subfig}
\usepackage[utf8]{inputenc}
\usepackage[colorlinks=true, allcolors=blue]{hyperref}

\usepackage{tikz}
\usetikzlibrary{decorations.markings}

\newcommand{\be}{\begin{equation}}
\newcommand{\ee}{\end{equation}}
\newcommand{\beq}{\begin{eqnarray}}
\newcommand{\eeq}{\end{eqnarray}}
\newcommand{\ba}{\begin{array}}
\newcommand{\ea}{\end{array}}

\makeatletter
\newcommand*{\rom}[1]{\expandafter\@slowromancap\romannumeral #1@}
\makeatother

\begin{document}

\tikzset{middlearrow/.style={
        decoration={markings,
            mark= at position 0.5 with {\arrow{#1}} ,
        },
        postaction={decorate}
    }
}


\title{A local probe for fractal boundaries}

\author{Rafael D. Vilela}%
 \email{rafael.vilela@ufabc.edu.br}
\affiliation{Universidade Federal do ABC, Santo Andr\'e, 09280-560 São Paulo, Brazil}
\author{Vitor M. de Oliveira}
\affiliation{Institute of Space Research, DLR, Berlin, 12489, Germany}

\author{Rafael M. Grisi}%
\affiliation{Universidade Federal do ABC, Santo Andr\'e, 09280-560  São Paulo, Brazil}

\date{\today}

\begin{abstract}
Multistable systems 
can exhibit fractal basin boundaries with the following property: their dimension takes on different values in different regions, implying that the relationship between measurement error and predictability of the asymptotic state varies along the basin boundary. Here, to probe basin boundaries locally, we introduce the concept of homothetic flows acting on the space of fractal sets. 
We argue that, for fractals that constitute the typical basin boundaries arising in nonlinear systems, a natural measure is induced by such flows. Given any point of the fractal set, we derive a scaling law for the probability of occupation along its normalized neighborhood. 
For multi-dimensioned basin boundaries, this allows for a straightforward inference of (i) the local uncertainty exponent and (ii) a boundary point's largest neighborhood where the dimension is lower than its global value.
For basin boundaries with uniform fractality, our findings are instrumental as well, as they provide a method for computing the uncertainty exponent which is alternative to the classical uncertainty method.

\end{abstract}



\maketitle


Final-state sensitivity is a remarkable case of interconnection between dynamics and geometry \cite{fss}. It corresponds to the hindering of one's ability to predict the asymptotic state of a multistable system due to the fractality of the boundary that separates basins of different attractors. Specifically, let $p$ be the probability of picking at random, with uniform distribution, an initial condition which, due to a measurement error of size $\epsilon$, can belong to the basins of two or more attractors --- such an initial condition is called an uncertain one. Then $p$ scales as: 
\begin{equation}
p\sim \epsilon^\alpha, 
\label{eq:uncertaintyscaling}
\end{equation}
where the uncertainty exponent $\alpha$ is the box-counting codimension of the basin boundary, i.e., $\alpha=N-D$ for a basin boundary of box-counting dimension $D$ in an $N$-dimensional phase space. Knowledge of the dimension is, as the above scaling law implies, both indispensable and sufficient for quantifying the necessary decrease in measurement error for achieving a desired level of shrinkage of the set of uncertain initial conditions. 

The scaling law (\ref{eq:uncertaintyscaling}) leads to a simple method for computing the dimension $D$ of basin boundaries, which was later named the {\em uncertainty method} \cite{MotterLetelier2000, vianaReview}. For basin boundaries characterized uniformly by a single fractal (box-counting) dimension, the uncertainty method is very suitable. There are, however, multistable systems exhibiting basin boundaries whose box-counting dimension displays different values in different regions --- so-called multi-dimensioned basin boundaries. This is the case when intertwined basin boundaries occur \cite{Grebogi1987}. This is also expected in systems exhibiting coexisting chaotic saddles \cite{Rodrigo, JFM}. 
Although the uncertainty method can still be employed in multiple regions of the basin boundary to compute the different values of $D$ \cite{Grebogi1987}, the procedure is in this case cumbersome \cite{sanjuanSciRep2}.

Here we propose the use of {\em homothetic flows} in the space of fractal subsets of $\mathbb{R}$ to probe the boundary's local fractal structure. We claim that, for basin boundaries occurring in typical nonlinear systems, an invariant measure arises for the forward dynamics in the normalized neighborhood of any given point belonging to the basin boundary. Scale invariance implies that the probability of occupation of the normalized neighborhood with other points of the fractal boundary decays as a power law. We show that the governing exponent is precisely the uncertainty exponent $\alpha$. Our findings lead to a simple method to locally quantify the fractality of multi-dimensioned basin boundaries. 

{\em Local box-counting dimension ---} To start with, let $\Sigma$ be the (non-empty by assumption) intersection of a given basin boundary with some line $l$ in phase space. Clearly, the dimension of $\Sigma$ is in the range $[0,1]$.  
We use $l$ as a coordinate axis and let $z$ be a point of $\Sigma$, identified by its
cartesian coordinate along $l$. The quantity of interest here is the {\em local box-counting dimension} of the basin boundary at $z$, defined as
\begin{equation}
D(z)=\displaystyle\inf_{\epsilon >0} \{D_{0}(\Sigma \cap B_{\epsilon}(z))\},    
\label{eq:Dlocal}
\end{equation}
where $D_0 (S)$ is the box-counting dimension of the set $S$ and $B_{\epsilon}(z)$ is the open interval $(z-\epsilon, z+\epsilon)$. Note that, for uniform basin boundaries, $D(z)$ yields the same value for any choice of $z \in \Sigma$.

{\em Homothetic flows and natural measure ---} For each $z$ in $\Sigma$, we define the set $\Sigma_z \equiv \{y-z: y\in \Sigma\}$. This is simply the set $\Sigma$ under a translation that places $z$ at the origin. Let $S=\{\Sigma_z : z \in \Sigma\}$. Note that this is a set of subsets of $\mathbb{R}$.
Now let $\lambda>1$ be fixed. We define the {\em homothetic flow} as the following one-parameter ($t \in \mathbb{R}$) family of transformations $\phi_{t}^{\lambda}:S\to S$:
\begin{equation}
\phi_{t}^{\lambda}:\Sigma_z \mapsto \lambda^t \Sigma_z \equiv\{\lambda^t (y-z): y\in \Sigma\}.
    \label{flow}
\end{equation}
$\phi_{t}^{\lambda}$ forms a group under composition. In particular, $\phi_{s+t}^{\lambda}=\phi_{s}^{\lambda}\circ \phi_{t}^{\lambda}$ and $\phi_{0}^{\lambda}=id$.
It is clear that, when $\Sigma_z$ is a Cantor set as we assume henceforth, $\phi_{t}^{\lambda}$ does not induce a natural measure. However, if restricted to a normalized neighborhood of $0$, it can induce a natural measure in the forward dynamics (i.e., for $t>0$), as we now argue. Let $X_t \equiv \phi_{t}^{\lambda}(\Sigma_z)\cap [0, 1]$. Note that $X_t$ is a Cantor set and that $0 \in X_t$. Without loss of generality, let us assume that $0$ is a right-hand limit point of $X_t$. As $t \to -\infty$, $X_t$ shrinks to the origin. However, the forward dynamics is expected to induce a natural measure for typical fractal basin boundaries. In fact, except for the cases of undriven dissipative systems \cite{prl2013} and decaying open flows \cite{vilela2021}, typical boundaries are ``skinny" (i.e., zero-Lebesgue-measure) \cite{skinny} but not ``slim" \cite{prx2017} (i.e., having a scale-dependent dimension that decays with resolution) fractals. We divide the interval $[0, 1]$ into $1/\delta$ subintervals of size $\delta \ll 1$ and check, for each $t>0$, whether the $i$-th subinterval is occupied or not with points of $\phi_{t}^{\lambda}(\Sigma_z)$. This provides a coarse grained description of $\phi_{t}^{\lambda}(\Sigma_z)$ among $2^{1/\delta}$ possible states: either a ``0" or a ``1" is assigned to each subinterval depending on it being empty or occupied, respectively. The natural measure is defined by the relative frequencies with which the states are visited in the limit of an infinitely large time window. We conjecture that such a measure exists for boundaries that are skinny but not slim fractals. 

{\em Probability of occupation ---} Let $z \in\Sigma$ be fixed (equivalently, we choose a specific set $\Sigma_z$). For $x\equiv x_i =i\delta$, with $i=1,2,...,1/\delta$, we define $f_{\delta}(x)$ to be the frequency of occupation of the $(x/\delta)$-th interval with points of $\phi_{t}^{\lambda}(\Sigma_z)$ as the time window goes to infinity. 

We first note that $f_{\delta}(x )$ must be a homogeneous function of degree zero, i.e.,  
\begin{equation}
f_{k \delta}(k x)=f_{\delta}(x),  
\label{eq:homogeneous}
\end{equation}
where $k \delta \ll1$ and $k x <1$ should be observed ($k$ should be identified with the magnification factor $\lambda^t$). Accordingly, $f$ must depend on the ratio $\delta/x$ only. The statistical self-similarity of fractal sets (such as $X_t$) then suggests the following {\em Ansatz}:
\begin{equation}
f_{\delta}(x)\sim\left(\frac{\delta}{x}\right)^\gamma.  
\label{eq:ansatz}
\end{equation}

Now let $N_t (\delta)$ be the number of intervals of size $\delta$ necessary to cover $X_t$. On the one hand, $\langle N_t (\delta)\rangle_t = \sum_{i=1}^{\delta^{-1}}f_{\delta}(x)$, where the average is taken over a large time window. Since $\delta \ll 1$, the sum above can be approximated as $\langle N(\delta)\rangle_t \sim \int_{0}^{\delta^{-1}} s^{-\gamma} ds \sim \delta^{\gamma -1}$, where we have used the fact that $\gamma <1$ necessarily holds, as we argue below.  
On the other hand, the definition of the local box-counting dimension, Eq. (\ref{eq:Dlocal}), implies that $\langle N(\delta)\rangle_t \sim \delta^{-D}$, where $D\equiv D(z)$. From these two independent relations fulfilled by $\langle N(\delta)\rangle_t$, we are led to $\gamma=1-D$, from which:
\begin{equation}
f_{\delta}(x)\sim  \left(\frac{\delta}{x}\right)^{1-D}.
\label{eq:scaling}    
\end{equation}
The scaling relation (\ref{eq:scaling}) is the central result of this work. Note that $\gamma$ is equal to the uncertainty exponent $\alpha$.

Finally, we argue that $\gamma$ must be bounded by unity. The frequency of occupation for the interval of size $k\delta$ at position $kx$ must be smaller than the sum of the frequencies of occupation for the $k$ subintervals of size $\delta$ placed between positions $kx$ and $k(x+\delta)$ --- the equality would hold in the extreme case (ruled out for fractal sets) when the simultaneous occupation of two or more of the latter subintervals never occurs. Therefore,
$$
f_{k\delta}(kx) < k f_{\delta}(kx), 
$$
from which, using the scaling relation (\ref{eq:ansatz}), we obtain $\gamma~<~1$.

\begin{figure}[h!]
\begin{center}
\includegraphics[scale=0.56]{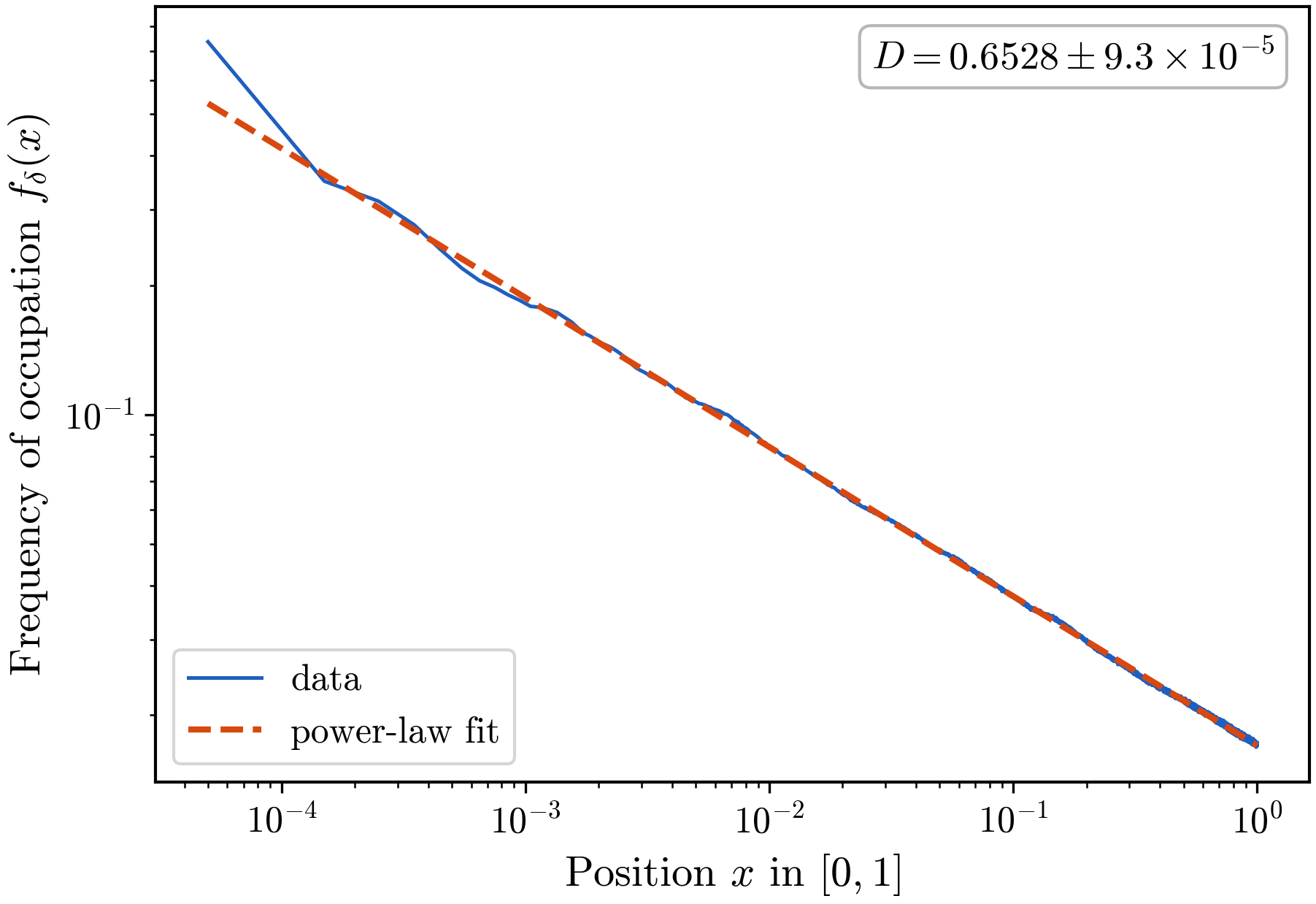}
\caption[]{Probability of occupation $f_{\delta}(x)$ for the map (\ref{eq:cubic}) as a function of $x \in [0, 1]$ for $\delta = 10^{-4}$.}
\label{fig:histogram}
\end{center}
\end{figure}

{\em A numerical example --- } Consider the map given by
\begin{equation}
    x_{n+1}=x_{n}+10x_n (2x_n -1)(x_n -1).
    \label{eq:cubic}
\end{equation}
It has an invariant Cantor set in $[0, 1]$ which is the boundary for the basins of $\pm \infty$. The classical uncertainty method gives the numerical value $D=1-\alpha=0.651$ for the box-counting dimension of that boundary. Figure \ref{fig:histogram} shows the numerically calculated probability of occupation $f_{\delta}(x)$ for a fixed value of $\delta$. We observe an excellent agreement with our theoretical prediction, the scaling (\ref{eq:scaling}).

{\em Local estimation of $D$ --- } We now introduce an algorithm for the inference of the local box-counting dimension --- cf. (\ref{eq:Dlocal}). Note that, for fixed $x=1$, the scaling (\ref{eq:scaling}) reads $f_{\delta}(1)\sim \delta^{1-D}$. The algorithm reads as follows. For each $\delta$ within a given range that spans several orders of magnitude, do: starting from a point $x_1$ far from a boundary point $z$,  build a sequence of points $(x_{j+1})\equiv z+(1-\delta)(x_j -z)$, with $1\leq j \leq N_0 \equiv N_0 (\delta)$ such that $|x_{N_0} -z|$ reaches the machine precision. Count the number of basin changes of the orbits of subsequent points $x_j$ and $x_{j+1}$. This provides a numerical estimate for $f_{\delta}(1)$. Figure \ref{fig:localDcubic} shows the result of applying this algorithm to the map (\ref{eq:cubic}). The numerically obtained value of $D_z$ matches the dimension of the boundary, as expected, since in this case we have a single-dimensioned boundary.

\begin{figure}[h!]
\begin{center}
\includegraphics[scale=0.56]{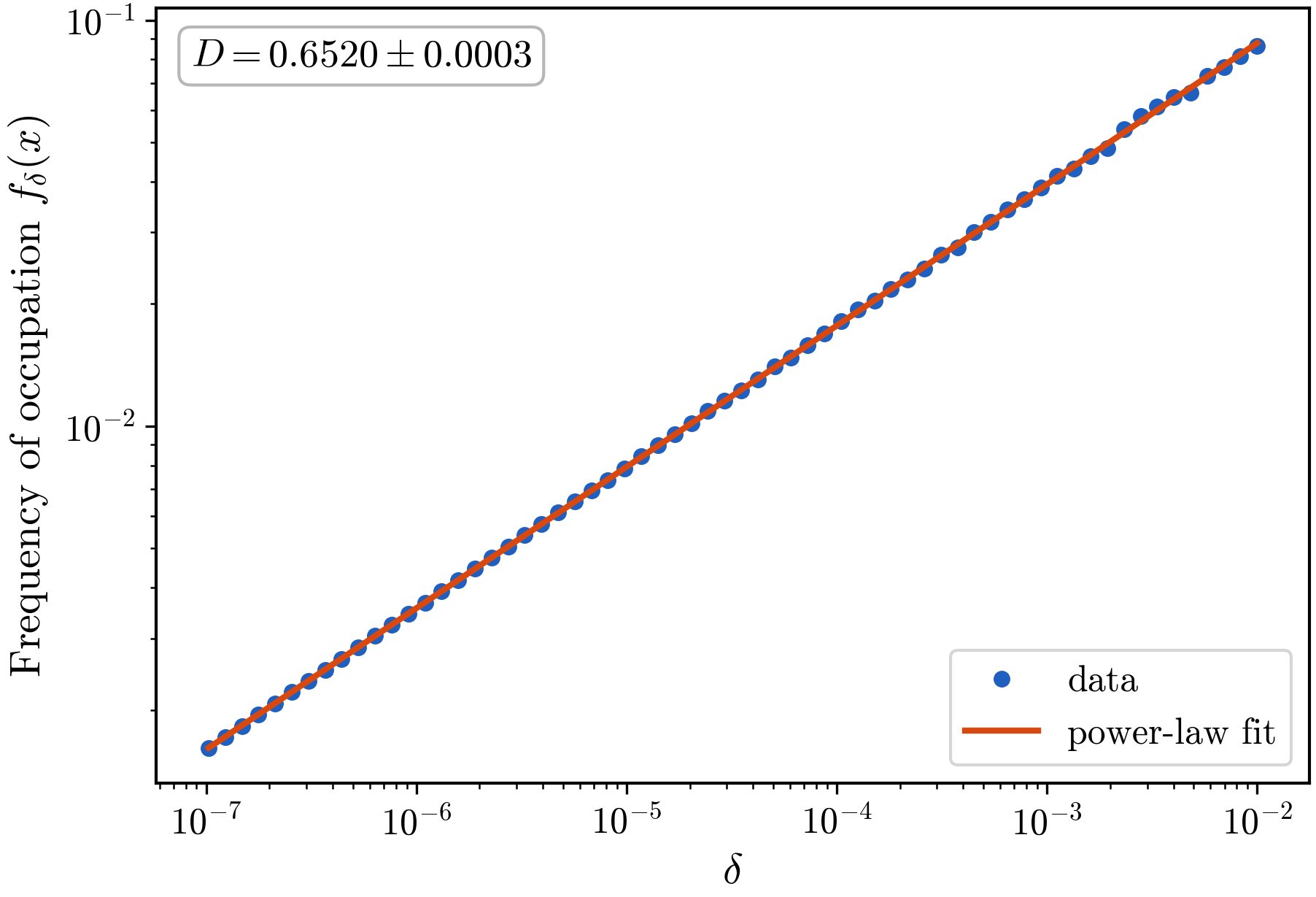}
\caption[]{Probability of occupation $f_{\delta}(1)$ for the map (\ref{eq:cubic}) as a function of $\delta$.}
\label{fig:localDcubic}
\end{center}
\end{figure}

{\em Largest neighborhood with the local dimension --- } The scaling (\ref{eq:scaling}) suggests an algorithm to find the largest value of $\epsilon$ which can be used numerically to evaluate the local box counting dimension at a point $z\in\Sigma$ --- cf. definition ($\ref{eq:Dlocal}$) --- in the case of multi-dimensioned boundaries. Let $\Sigma$ be a fractal boundary of box-counting dimension $D$ which contains a point $z$ with the property that $D(z)<D$. To find the largest value of $\epsilon$ (say $\tilde\epsilon$) such that the set $\Sigma_z \cap [0, \epsilon)$ has dimension $D(z)$, we proceed as follows. Starting at a point $x_1 \in l$, we check the basins to which each of the points of the sequence $(x_{j+1})\equiv (1-\delta)x_j$ belong. If subsequent points belong to distinct basins, we count an event of basin change. In principle, we are thereby estimating $f_{\delta}(1)$, as discussed above. However, if $D(z)<D$, the frequency of basin changes decreases as soon as $(x_j)$ enters the region $[0,\tilde\epsilon)$. By means of a sliding-window average, we can therefore estimate the value of $\tilde\epsilon$.

\begin{figure}[h!]
\begin{center}
\includegraphics[scale=0.36]{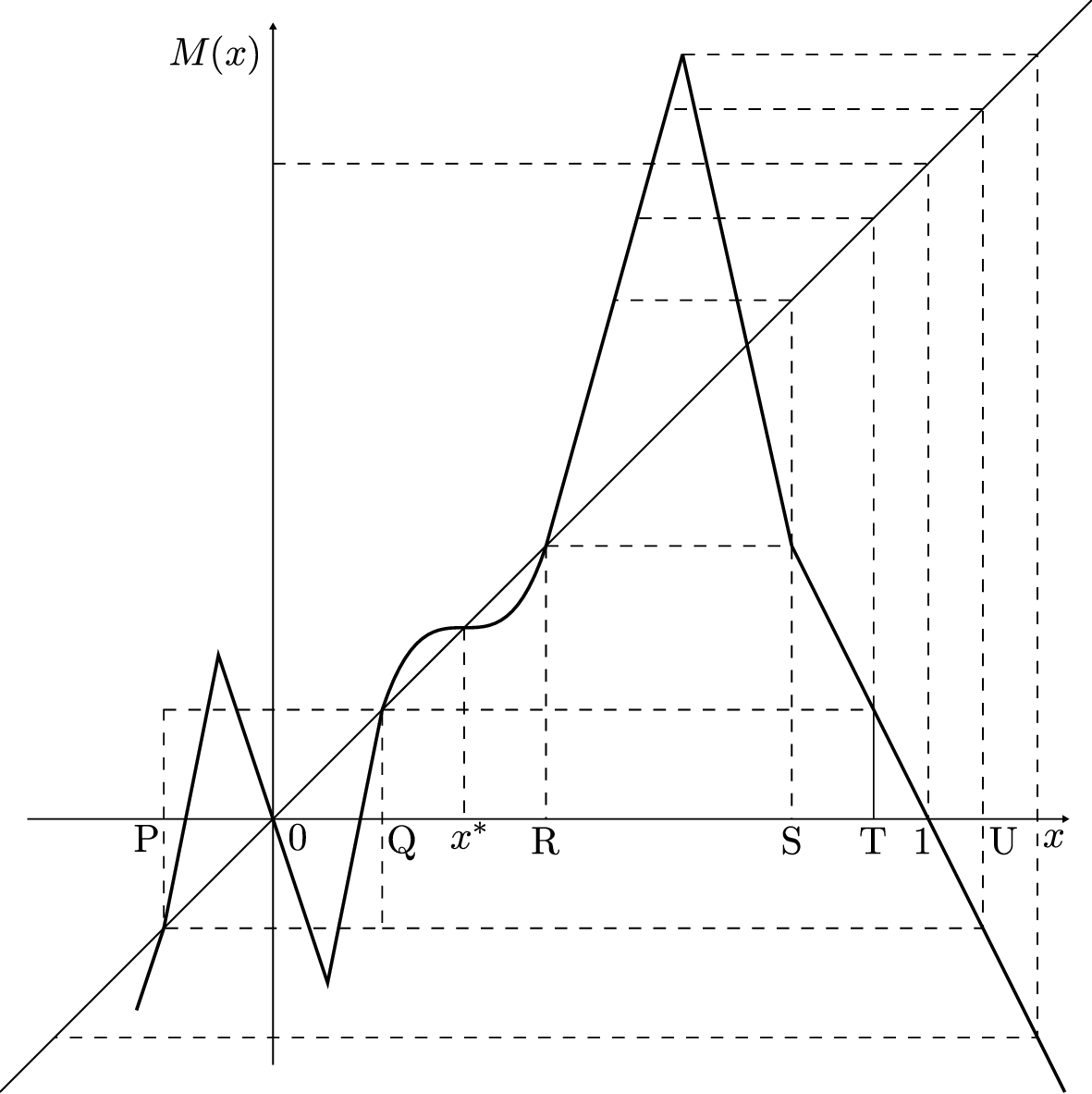}
\caption[]{Map exhibiting intertwined fractal basin boundaries, modified from \cite{Grebogi1987}. The parameters are $P=-0.01$, $Q=0.01$, $R=0.1$, $S=0.9$. The unspecified angular coefficients of the piecewise affine components are 9.8, -7.8, 9.8, 2.3, and -2.3.}
\label{fig:mapaintertwined}
\end{center}
\end{figure}

We have applied this algorithm to the one-dimensional map reproduced in Figure \ref{fig:mapaintertwined}. It is a modified version of a map introduced in \cite{Grebogi1987} to illustrate the appearance of intertwined fractal boundaries. Its piecewise affine components allow the analytical calculation of the two values of the box-counting dimensions that can appear in different regions of the basin boundary. For the chosen parameters (cf. Figure \ref{fig:mapaintertwined}), such values are approximately $0.4986$ and $0.8322$. Figure \ref{fig:localDcubic} shows that, for some specific boundary point $z_1$, our algorithm leads to $\tilde\epsilon \approx 0.06$ (see the reference vertical green line). This means that, for that specific boundary point, the boundary's measured dimension in the region $[z_{1}, z_{1}+0.06)$ will be $0.4986$ rather than $0.8322$.

\begin{figure}[h!]
\begin{center}
\includegraphics[scale=0.56]{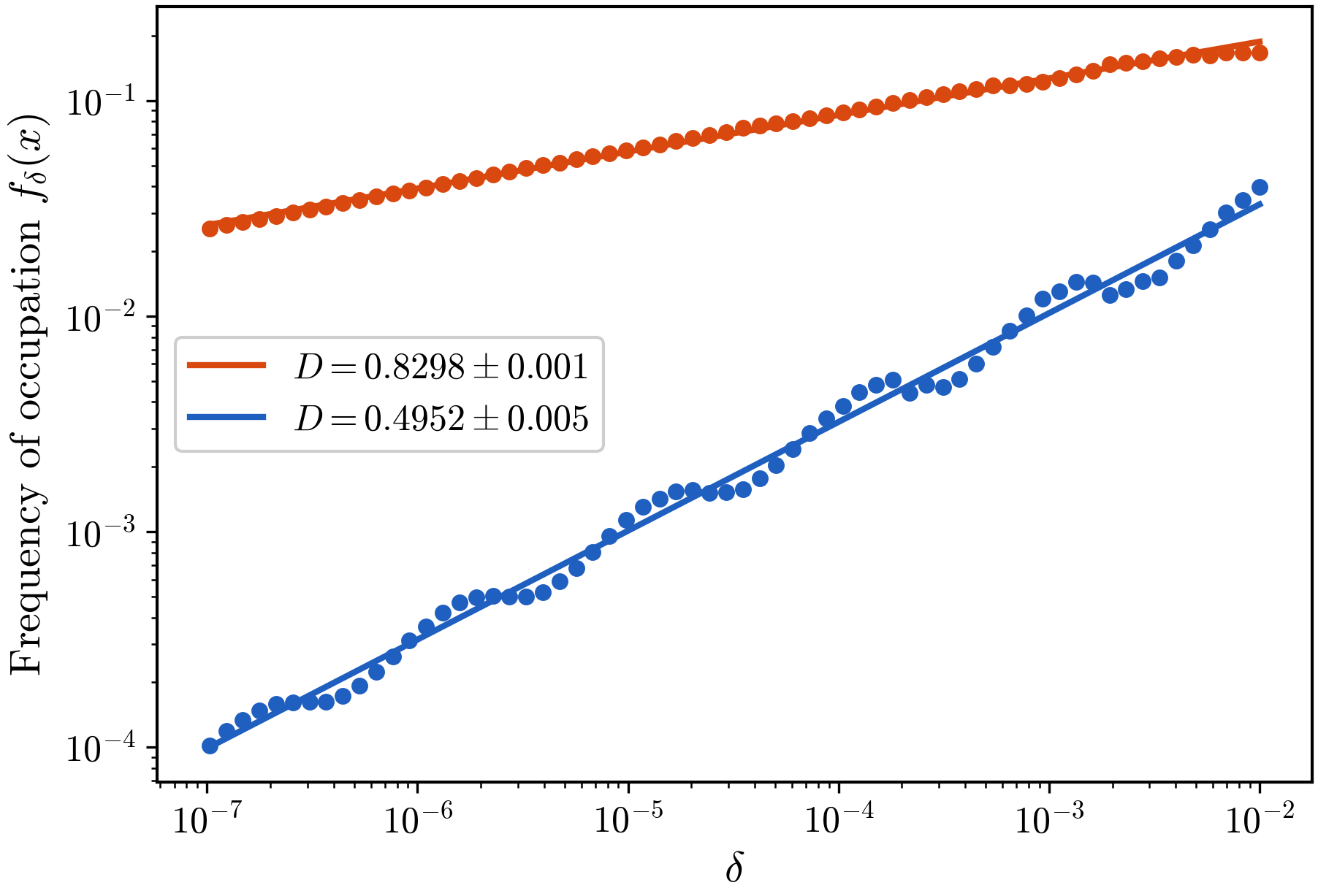}
\caption[]{Probability of occupation $f_{\delta}(1)$ for the map shown in Figure \ref{fig:mapaintertwined} as a function of $\delta$. The exponents of the power laws are the local dimensions measured at different boundary points. }
\label{fig:2dimensions}
\end{center}
\end{figure}

Figure \ref{fig:2dimensions} shows the outcome of applying our algorithm for the inference of the local box-counting dimension to two different points of the basin boundary --- each one yielding a different local value.

\begin{figure}[h!]
\begin{center}
\includegraphics[scale=0.46]{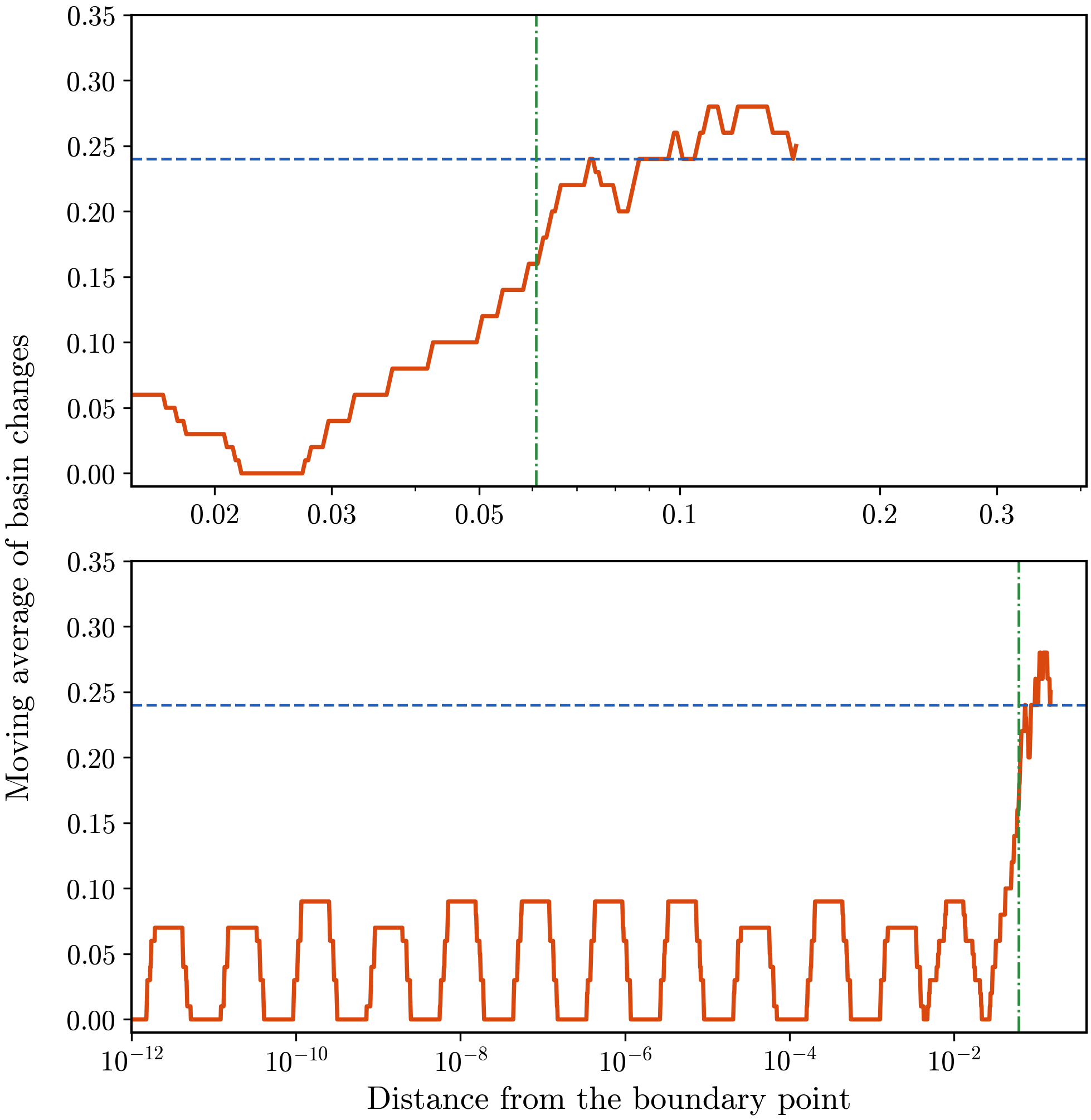}
\caption[]{Frequency of basin changes averaged over a sliding window of size $100$ for some boundary point obtained using the bisection method. Note the abrupt decrease at $\tilde\epsilon \approx 0.06$. The top panel corresponds to a magnification of the lower one in the transition region.}
\label{fig:localDcubic}
\end{center}
\end{figure}

{\em Conclusions --- } We have proposed a local approach to fractal boundaries. The homothetic flows introduced here allow for the local scrutiny of boundaries. In particular, a local method to obtain the uncertainty exponent is introduced. Also, for multi-dimensioned boundaries, a straightforward algorithm to measure the largest neighborhood of a given boundary point where the dimension is lower than its global value is presented. 

\vspace{5mm}

{\em Acknowledgments:} This study was financed in part by the Coordenação de Aperfeiçoamento de Pessoal de Nível Superior - Brasil (CAPES) - Finance Code 001.

\newpage

\bibliography{article}
\end{document}